\documentclass[
    aps,
    reprint,
    prr, superscriptaddress,
    amsmath,
    amssymb
]{revtex4-2}

\RequirePackage[T1]{fontenc}

\RequirePackage{graphicx}
\usepackage{amsmath}
\usepackage{empheq}
\usepackage{mathrsfs}
\usepackage{etoolbox}
\usepackage{multirow}
\usepackage[normalem]{ulem}
\usepackage[table]{xcolor}
\usepackage{colortbl}
\usepackage{comment}
\usepackage{array}
\usepackage{siunitx}
\usepackage{amssymb}
\usepackage{makecell}
\usepackage{tabularx}
\usepackage{physics}
\usepackage{framed}
\usepackage[mathscr]{euscript}
\RequirePackage[colorlinks,citecolor=blue,urlcolor=blue,linkcolor=blue]{hyperref}

\def\bgao{{$\beta-$}Ga$_2$O$_3\ $}

\def\wcm{{W cm$^{-2}$ }}
\def\etal{\textit{et al.}}

\usepackage{orcidlink}

\begin{document}

\title{Measurement of Two- And Four-Photon Absorption Coefficients of [100]
$\boldsymbol{\beta-\mathrm{Ga_2O_3}}$ in the TW/cm$\mathrm{^2}$ Intensity Regime}


\author{Sagar Dam \orcidlink{0009-0009-2829-4008
}}
\thanks{Email: mr.sagardam@gmail.com}
\author{Maneesha Narayanan \orcidlink{0000-0002-8850-5219}}
\author{Sk Rakeeb \orcidlink{0009-0006-6457-3336}}
\author{Thomas Augustin}
\author{Varun Joshi}
\author{Ameya Parab \orcidlink{0009-0008-5440-9991}}
\author{Arnab Bhattacharya \orcidlink{0000-0003-4187-5025}}
\author{G. Ravindra Kumar \orcidlink{0000-0002-2324-2825
}}
\thanks{Email: grktifr@gmail.com (Corresponding author)\\}
\affiliation{Tata Institute of Fundamental Research, Homi Bhabha Road, Colaba, Mumbai 400005, India}


\begin{abstract} 
We investigate the nonlinear absorption response of unintentionally 
doped single-crystal $\beta-\mathrm{Ga_2O_3}$ using femtosecond 
open-aperture $z$-scan measurements at 405 and 810 nm over a range 
of incident laser intensities. The dominant multiphoton absorption 
orders are investigated through the intensity dependence of the 
fractional absorption. The extracted power-law exponents are 
consistent with two-photon absorption at 405 nm and four-photon 
absorption at 810 nm. The corresponding absorption coefficients 
are determined by fitting the measured transmission profiles 
using analytical multiphoton absorption models. The results 
indicate relatively weak multiphoton absorption compared with 
previously reported values for several semiconductor materials, 
highlighting the potential of $\beta-\mathrm{Ga_2O_3}$ for 
high-intensity photonic applications.
\end{abstract}

\maketitle

\section{Introduction}

\begin{figure*}
    \centering  
    \fbox{\includegraphics[width=\dimexpr\linewidth-2\fboxsep-2\fboxrule\relax]{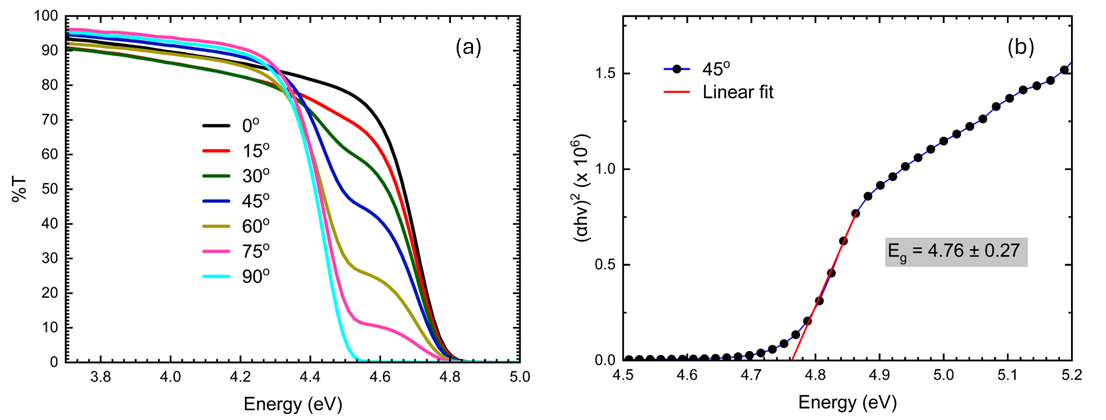}}
    \caption{{{(a) Polarization-dependent transmission spectra of \bgao~near the band-edge region, recorded from $E$ $\parallel$ $b$ to $E$ $\parallel$ $c$. Here $E$ is vertically polarized and the crystal is rotated from $b$ = 0\textdegree\ ($E$ $\parallel$ $b$ ) to $c$ = 90\textdegree\  ($E$ $\parallel$ $c$). (b) Tauc plot corresponding the scan direction (45\textdegree \ to the $b$ axis) of the \bgao~crystal. The associated error is determined using uncertainty propagation from the slope and intercept of the linear fit.}}}
    \label{transmission}
\end{figure*}

Among the crystalline polymorphs of gallium oxide 
($\alpha$, $\beta$, $\gamma$, $\delta$, and $\epsilon$) 
\cite{Stepanov,tadjer_ECS_2018,4kumar2013structure}, 
\bgao has attracted considerable attention owing to its wide 
bandgap ($\sim4.8$ eV), high breakdown field, and suitability 
for bulk single-crystal growth 
\cite{7higashiwaki2018guest,chikoidze2017p,8tsao2018ultrawide,
11pearton2018review,13tadjer2022toward,5zhou2021gallium,
6sun2021ultrafast}. These properties make it a promising 
material for power electronics, optoelectronics, photodetection, 
and integrated photonics 
\cite{9zhou2021gallium,10mu2018ti,12zhang2021new,
14zhou2019demonstration,15yamaoka2019characteristics,
16tan2020low,17cho2020highly,18marcinkevivcius2020ultrafast,
19he2020nonlinear,20singh2021ultrafast,21koksal2018measurement,
22othonos2010carrier,23jamwal2024advanced,25jubu2024optical}.

The wide bandgap of \bgao enables optical transmission over 
a broad spectral range, making it attractive for waveguide 
and resonator applications. Under intense laser irradiation, 
however, multiphoton absorption can introduce additional 
optical losses even at photon energies considerably below 
the bandgap. Quantitative characterization of such nonlinear 
absorption processes is therefore important for assessing 
the suitability of \bgao for high-intensity photonic 
applications.

Chen \etal~\cite{28chen2018characterizations} investigated 
the nonlinear optical response of the $(010)$ and 
$(\bar{2}01)$ planes of \bgao, reporting two-photon absorption 
(TPA) coefficients of 1.2 and 0.6 cm/GW, respectively, 
together with their polarization-dependent nonlinear 
refractive indices. Sun \etal~\cite{26sun2021free} studied 
the nonlinear optical response under excitation with 
355 nm, 8 ps laser pulses. Subsequently, Tian 
\etal~\cite{29tian2024dispersion} investigated the wavelength 
dependence of the TPA coefficient and nonlinear refractive 
index of undoped \bgao single crystals over the spectral 
range of 350--515 nm.

The spectral dependence of three-photon absorption and 
Kerr nonlinearity in pristine, Sn-doped, and Fe-doped 
\bgao was investigated by Sun 
\etal~\cite{27sun2022three} using 190 fs laser pulses 
over the wavelength range of 540--750 nm. Their results 
also demonstrated the influence of Fe doping on the 
three-photon absorption coefficient. Despite these 
investigations, higher-order multiphoton absorption, 
particularly four-photon absorption (FPA), remains 
relatively less explored in \bgao.

In this work, we investigate the nonlinear absorption 
response of unintentionally doped, [100]-oriented 
\bgao single crystals using femtosecond open-aperture 
$z$-scan measurements \cite{30sheik2002sensitive} at 
405 and 810 nm. The dominant multiphoton absorption 
orders are examined through the intensity dependence 
of the fractional absorption, followed by quantitative 
determination of the TPA and FPA coefficients using 
analytical transmission models. Measurements over 
different incident laser intensities enable an 
assessment of the nonlinear absorption response 
in the TW cm$^{-2}$ intensity regime.

\section{Crystal Preparation and Characterization}

Bulk single crystals of unintentionally doped (UID) \bgao 
were grown using the optical floating zone (OFZ) technique, 
a crucible-free crystal growth method in which a 
polycrystalline feed rod is melted using focused light 
\cite{hossain_ECSSSST_2019}. The feed rods were prepared 
from commercially available 99.999\% pure \bgao powder 
(ABSCO Ltd.). Crystal growth was performed in an Ar--O$_2$ 
atmosphere, yielding transparent and colourless single 
crystals \cite{narayanan_APL_2023}. The grown crystals 
were cleaved into slices with thicknesses ranging from 
80~$\mu$m to 1.5 mm and lateral dimensions of approximately 
$5\times5$ mm$^2$, exposing naturally smooth surfaces.

\bgao crystallizes in the monoclinic structure with 
space group $C2/m$ \cite{geller_JCP_1960}. Owing to its 
anisotropic crystal structure, its optical response 
depends on the polarization of the incident light 
relative to the crystallographic axes. 

Polarization dependent transmission spectra were 
recorded by rotating the crystal in-plane from the 
$b$-axis ($0^\circ$) to the $c$-axis ($90^\circ$) 
in intervals of $15^\circ$, as shown in 
Fig.~\ref{transmission}(a). The spectra exhibit a 
pronounced polarization dependence near the absorption 
edge. For the nonlinear absorption measurements 
presented in this work, the incident electric field 
was oriented at $45^\circ$ with respect to the 
crystallographic $b$-axis.

The optical bandgap corresponding to this polarization 
orientation was estimated using the Tauc plot shown 
in Fig.~\ref{transmission}(b), yielding 
$E_g=4.76\pm0.27$ eV.

\section{Experimental Setup}

\begin{figure*}
\centering
\includegraphics[width=\textwidth]{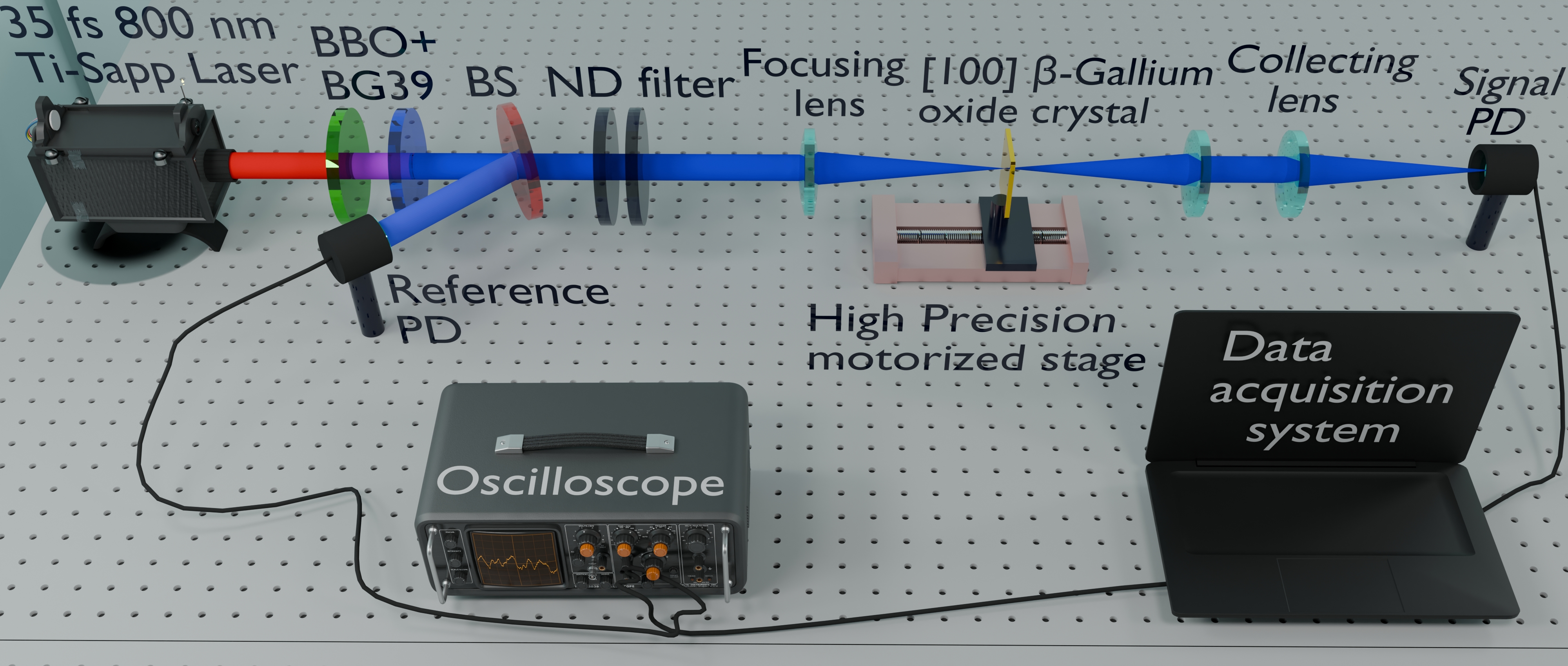}
\caption{{{Experimental setup for $z-$scan. The  BBO and BG filter are only used for the TPA experiment with 405 nm. A 
fused silica beam splitter (BS) sends a small part of the incoming beam to a reference photodetector to take account laser energy fluctuations. Combinations of Neutral Density Filters were used to vary input energy.
}}}
\label{setup}

\end{figure*}

Open-aperture (OA) $z$-scan measurements were performed 
using the single-beam experimental configuration shown 
in Fig.~\ref{setup}. A Ti:sapphire laser delivering pulses 
with a central wavelength of 810 nm, a spectral full 
width at half maximum (FWHM) of 37 nm, and a compressed 
pulse duration of 27 fs was employed.

For measurements at 405 nm, the second harmonic of the 
fundamental laser pulse was generated through type-I 
second-harmonic generation (SHG) in a 1 mm thick 
$\beta$-barium borate (BBO) crystal. A BG-39 filter was 
used to suppress the residual fundamental radiation. 
The laser pulses were focused onto the sample using 
a BK7 lens of focal length 30 cm for 810 nm and an 
achromatic lens of focal length 8 cm for 405 nm. 
Calibrated neutral density (ND) filters were employed 
to vary the incident pulse energy.

The sample with a thickness of 80 $\mu$m was mounted on a motorized linear 
translation stage (Physik Instrumente) with a spatial 
resolution of 1~$\mu$m. The transmitted pulse energy 
was monitored as the sample was translated through 
the focal region. A reference photodiode was used 
to account for shot-to-shot fluctuations in the 
incident laser energy. The transmitted radiation 
was collected using a biconvex lens and directed 
onto a signal photodiode. Both photodiode signals 
were recorded using a Tektronix 1 GHz oscilloscope.

The laser was operated at a repetition rate of 
10 Hz to minimize cumulative thermal effects. 
The transmitted signal was corrected for incident 
energy fluctuations and normalized to its value 
far from the focal region, where nonlinear absorption 
was negligible.

For the measurements at 810 nm, the pulse duration 
at the sample was estimated to be 45 fs by accounting 
for the group-velocity dispersion introduced by the 
optical components along the beam path. For the 
frequency-doubled pulses at 405 nm, a pulse duration 
of approximately 200 fs was assumed based on the 
measurements reported by Aparajit 
\etal~\cite{aparajit2023femtosecond}.

\section{RESULTS}

\subsection{Determination of the dominant multiphoton absorption orders}

The photon energies corresponding to excitation wavelengths of 
405 and 810 nm are 3.06 and 1.53 eV, respectively. Considering 
the measured optical bandgap of 4.76 eV, two-photon absorption 
is energetically allowed at 405 nm, whereas four-photon absorption 
is expected at 810 nm. However, the proximity of the three-photon 
excitation energy (4.59 eV) to the optical bandgap, together with 
the finite spectral bandwidth of the laser pulse, motivates an 
investigation of the dominant multiphoton absorption order.

\begin{figure}[h]
    \centering
    \includegraphics[width=\linewidth]{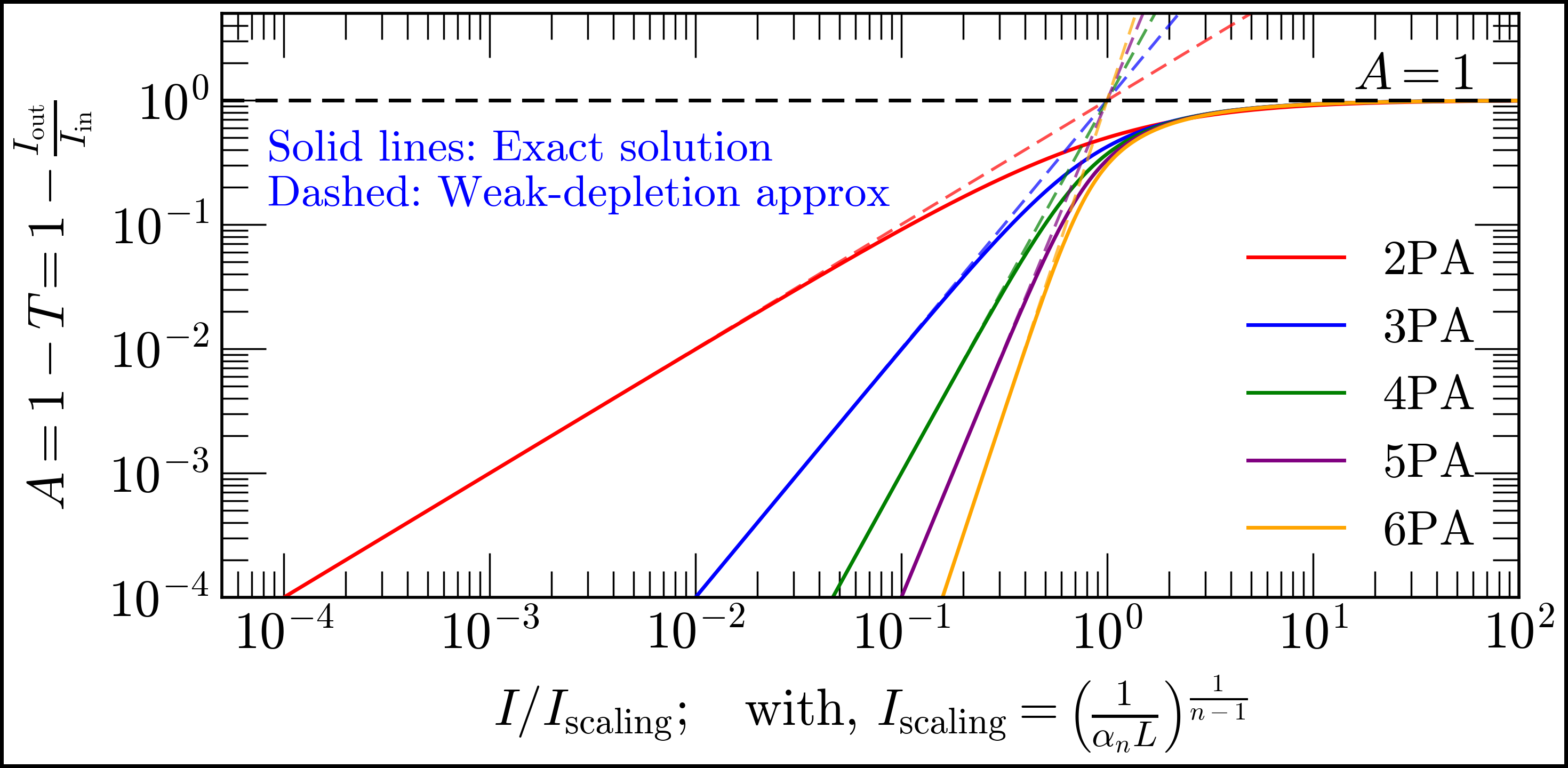}
    \caption{Exact fractional absorption for $n$-photon absorption 
processes ($n=2$--6) as a function of the normalized incident 
intensity. Solid and dashed curves represent the exact solution 
and its weak-depletion approximation, respectively.}
    \label{fig:exact absorption coefficient}
\end{figure}

\begin{figure*}
    \centering
    \includegraphics[width=\linewidth]{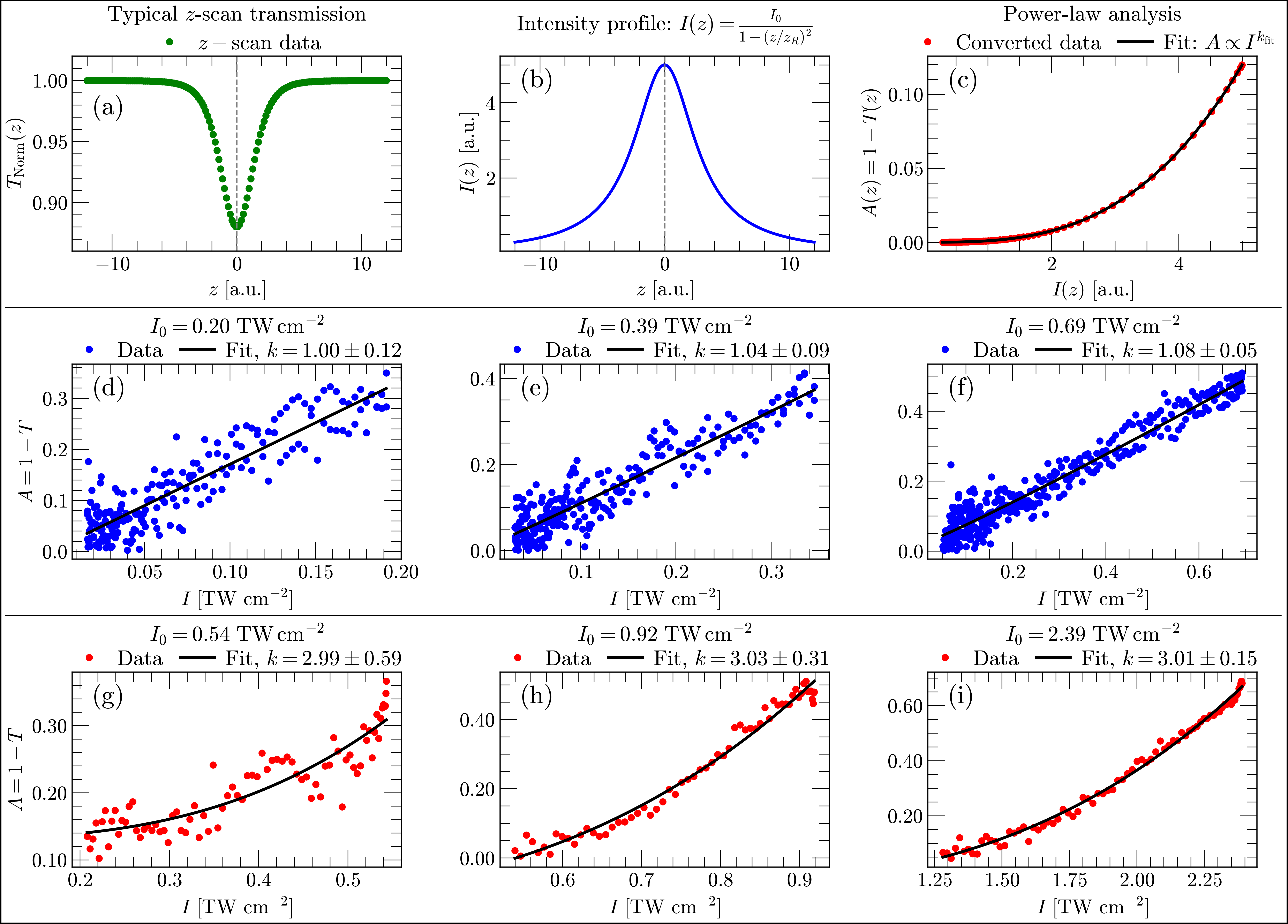}
    \caption{Determination of the dominant multiphoton absorption 
orders. (a)-(c) Illustration of the analysis procedure using 
simulated data. (d)-(f) Experimental data at 405 nm (blue) 
and (g)-(i) at 810 nm (red) for different peak intensities. 
Black curves represent power-law fits ($A=c_1I^k+c_2$), 
yielding $k\approx1$ and $k\approx3$, consistent with dominant 
two- and four-photon absorption, respectively.}
    \label{fig:powerlaw_fit}
\end{figure*}

For a dominant $n$-photon absorption process, neglecting linear 
absorption, the intensity propagation equation is given by $\frac{\partial I}{\partial s}=-\alpha_n I^n$. Where $\alpha_n$ is the $n$-photon absorption coefficient and 
$s$ denotes the propagation distance inside the material. 
Integrating over the sample thickness $L$, we obtain

$$\int_{I_{\mathrm{in}}}^{I_{\mathrm{out}}}
\frac{dI}{I^n}=-\alpha_n\int_0^L ds.$$

\noindent For $n>1$, the transmitted intensity is given by

$$
I_{\mathrm{out}}=
\frac{I_{\mathrm{in}}}
{\left[1+(n-1)\alpha_n L I_{\mathrm{in}}^{n-1}
\right]^\frac{1}{n-1}}.
$$

\noindent The corresponding local fractional absorption is therefore:

$$
A=1-\frac{I_{\mathrm{out}}}{I_{\mathrm{in}}}
=1-\left[1+(n-1)\alpha_n L I_{\mathrm{in}}^{n-1}
\right]^{-\frac{1}{n-1}}$$

Defining a characteristic intensity scale,
$I_{\mathrm{scaling}}=
\left(\frac{1}{\alpha_n L}\right)^\frac{1}{n-1},$ and 
$u=\left(\frac{I_{\mathrm{in}}}
{I_{\mathrm{scaling}}}\right)^{n-1}$, the fractional absorption in the weak-depletion limit 
($u\ll1$) can be approximated using a Taylor expansion as

\[A\approx 1-\left[1+(n-1)u\cdot\left(-\frac{1}{n-1}\right)+\mathcal{O}(u^2)\right]\approx u\]

\noindent Consequently yielding, $A\simeq\alpha_n L I_{\mathrm{in}}^{n-1}$.

The exact and approximate fractional absorption profiles 
for different multiphoton absorption orders are illustrated 
in Fig.~\ref{fig:exact absorption coefficient}.

For an incident laser pulse with Gaussian spatial and temporal 
intensity distributions, the measured fractional absorption 
in the weak-depletion regime is obtained by integrating over 
the beam cross-section and pulse duration:

$$
A(z)\simeq\alpha_n L
\frac{\displaystyle\int_{-\infty}^{\infty}
\int_0^\infty I^n(r,t,z)\,2\pi r\,dr\,dt}
{\displaystyle\int_{-\infty}^{\infty}
\int_0^\infty I(r,t,z)\,2\pi r\,dr\,dt}.
$$

\begin{figure*}
\centering
\includegraphics[width=\linewidth]{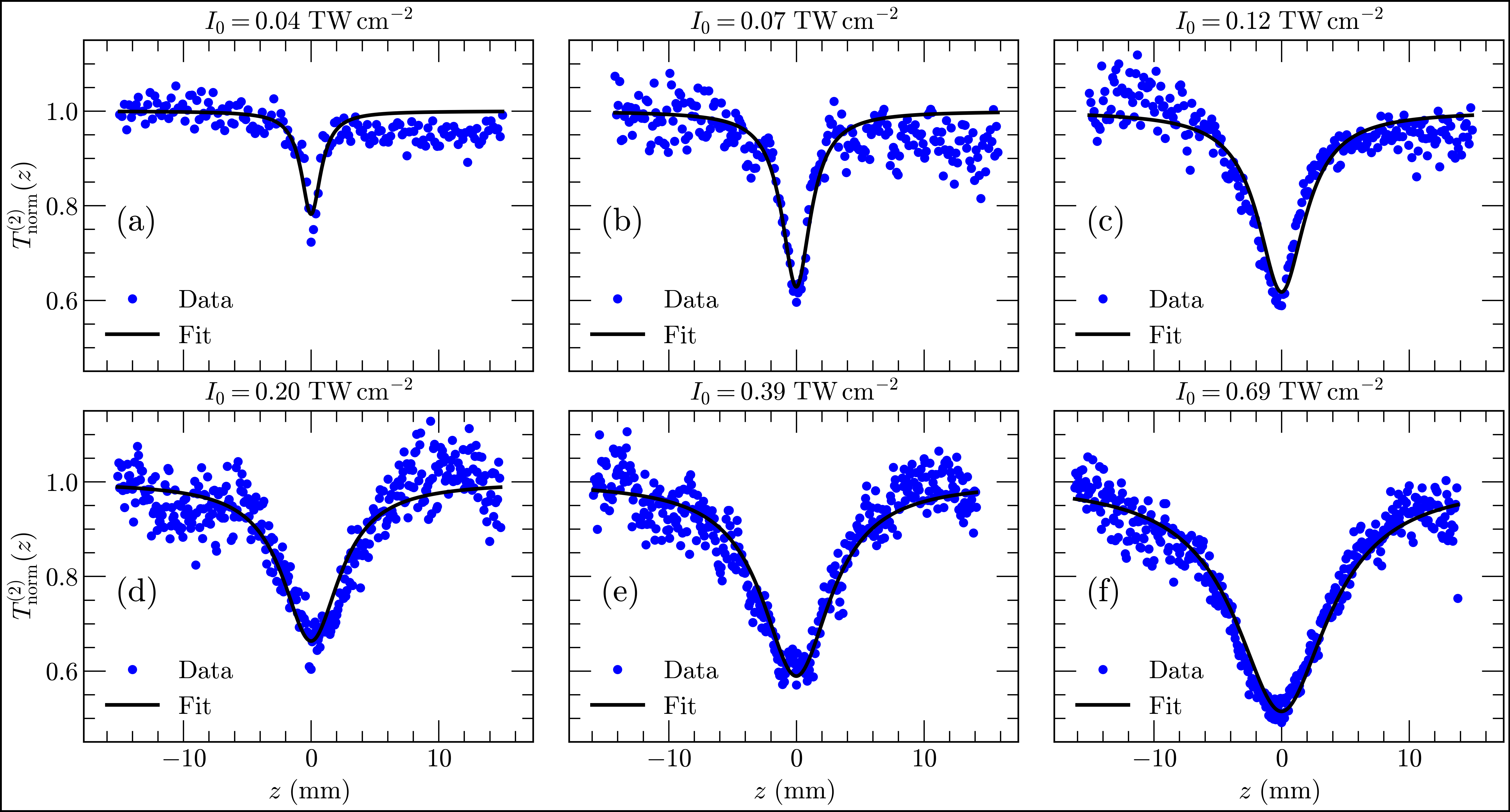}
\caption{Open-aperture $z$-scan transmission profiles of 
\bgao at 405 nm for six different peak intensities. 
Blue points represent experimental data, and black curves 
represent best fits (tabulated in Table \ref{table1}) to the full two-photon absorption 
transmission expression.}
\label{fitting for 2 photon absorption}
\end{figure*}

\noindent Performing the Gaussian integrals yields

\[
A(z)\simeq\frac{\alpha_n L}{n^{3/2}}
I_p^{n-1}(z),
\]

where $I_p(z)$ denotes the peak on-axis intensity at the 
sample position $z$. Thus, the power-law dependence on 
intensity is preserved after spatial and temporal averaging.

For a focused Gaussian beam, the peak on-axis intensity 
at the sample position is given by

\[
I_p(z)=\frac{I_0}{1+(z/z_R)^2},
\]

where $I_0$ is the peak intensity at focus and $z_R$ is 
the Rayleigh range.

The measured fractional absorption, $A(z)=1-T(z)$, is 
plotted against the corresponding intensity and fitted using $A=c_1 I_p^k+c_2$, where $c_1$ is a scaling coefficient, $k$ is the effective 
power-law exponent, and $c_2$ accounts for residual deviations 
from the normalized transmission baseline. In the weak-depletion 
limit, the dominant multiphoton absorption order is related to 
the exponent through $n=k+1$. The analysis procedure is 
illustrated in Fig.~\ref{fig:powerlaw_fit}(a)-(c).

The corresponding power-law fits to the experimental data at 
405 and 810 nm are presented in Fig.~\ref{fig:powerlaw_fit}(d)-(f) 
and (g)-(i), respectively. The extracted exponents are close 
to unity for excitation at 405 nm and close to three for 
excitation at 810 nm, consistent with dominant two- and 
four-photon absorption, respectively.

Since departures from the weak-depletion approximation can 
occur at higher absorption levels, the extracted exponents 
are regarded as effective indicators of the dominant 
absorption processes. The corresponding absorption 
coefficients are subsequently evaluated using the full 
multiphoton transmission expressions.

\subsection{Two-photon absorption coefficients}
For 405 nm input beam, we took the transmission signal and normalized it for six different peak intensities. The normalized transmitted signal vs the distance from focal point along with the fitting is plotted in Fig. \ref{fitting for 2 photon absorption}(a)-(f)

\subsubsection*{$\blacksquare$ Fitting}
\label{section: 2PA fitting}

The fitting for the normalized transmission of a Gaussian beam as a function of $z$ has been done with the  relationship given by~ \cite{theoretical_analysis_for_three_four-and_five-photon_absorption}: 

$$T_\text{norm}^{(2)}(z)=\frac{1}{q(z)\sqrt\pi}\int_{-\infty}^\infty\ln\left[1+q(z)e^{-t^2}\right]dt$$

\noindent where, $q(z)=\frac{I_0\alpha_2L}{1+z^2/z_R^2}$, and $z_R$ is the Rayleigh range of the beam.

\begin{figure}
\centering
  \includegraphics[width=\linewidth]{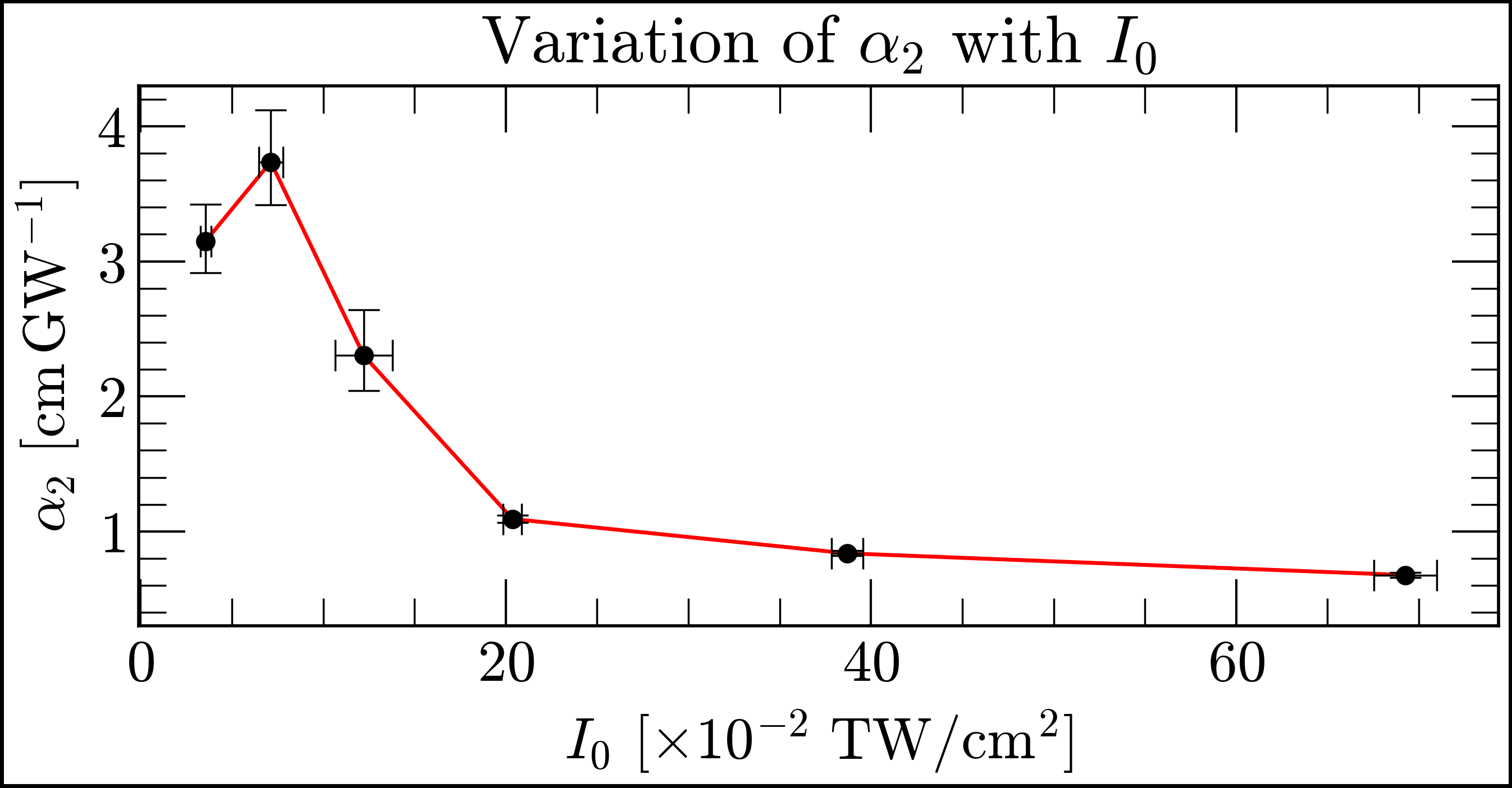}

\caption{Variation of the extracted two-photon absorption 
coefficient $\alpha_2$ with the peak incident laser 
intensity $I_0$.}
\label{TPA coefficient vs I}
\end{figure}

The fit for the different input energy (i.e. input peak intensity) are given in the following plot \ref{fitting for 2 photon absorption} and the values of $\alpha_2$ calculated from the fit are given in table \ref{table1} and summarized in Fig. \ref{TPA coefficient vs I}.

\begin{table}[h]
\centering
\caption{Table for fit values of $\alpha_2$ for different peak 
intensities ($I_0$). The positive and negative error bounds 
arising from the pulse-energy uncertainty are written in 
the standard asymmetric error format 
$\left(X^{+\epsilon_1}_{-\epsilon_2}\right)$.}
\label{table1}
\begin{ruledtabular}
\begin{tabular}{lcr} 
 \rule{0pt}{4mm} 
 $\color{black}E_0\ (\mu\text{J})$ & 
 $\color{black}I_0\ (\text{TW/cm}^2)$ & 
 $\color{black}\alpha_2\ (\text{cm/GW})$ \\ 
 \hline
 \rule{0pt}{4mm} $3.5\pm0.28$ & $0.04\pm0.003$ & $3.15^{+0.27}_{-0.23}$ \\ 
 \rule{0pt}{4mm} $7\pm0.65$    & $0.08\pm0.007$ & $3.74^{+0.38}_{-0.32}$ \\
 \rule{0pt}{4mm} $12\pm1.53$   & $0.14\pm0.018$ & $2.30^{+0.34}_{-0.26}$ \\
 \rule{0pt}{4mm} $20\pm0.5$    & $0.21\pm0.005$ & $1.09^{+0.03}_{-0.03}$ \\
 \rule{0pt}{4mm} $38\pm0.85$   & $0.4\pm0.009$  & $0.84^{+0.02}_{-0.02}$ \\
 \rule{0pt}{4mm} $68\pm1.68$   & $0.71\pm0.017$ & $0.68^{+0.02}_{-0.02}$ \\
\end{tabular}
\end{ruledtabular}
\end{table}

\begin{figure*}
\centering
\includegraphics[width=\linewidth]{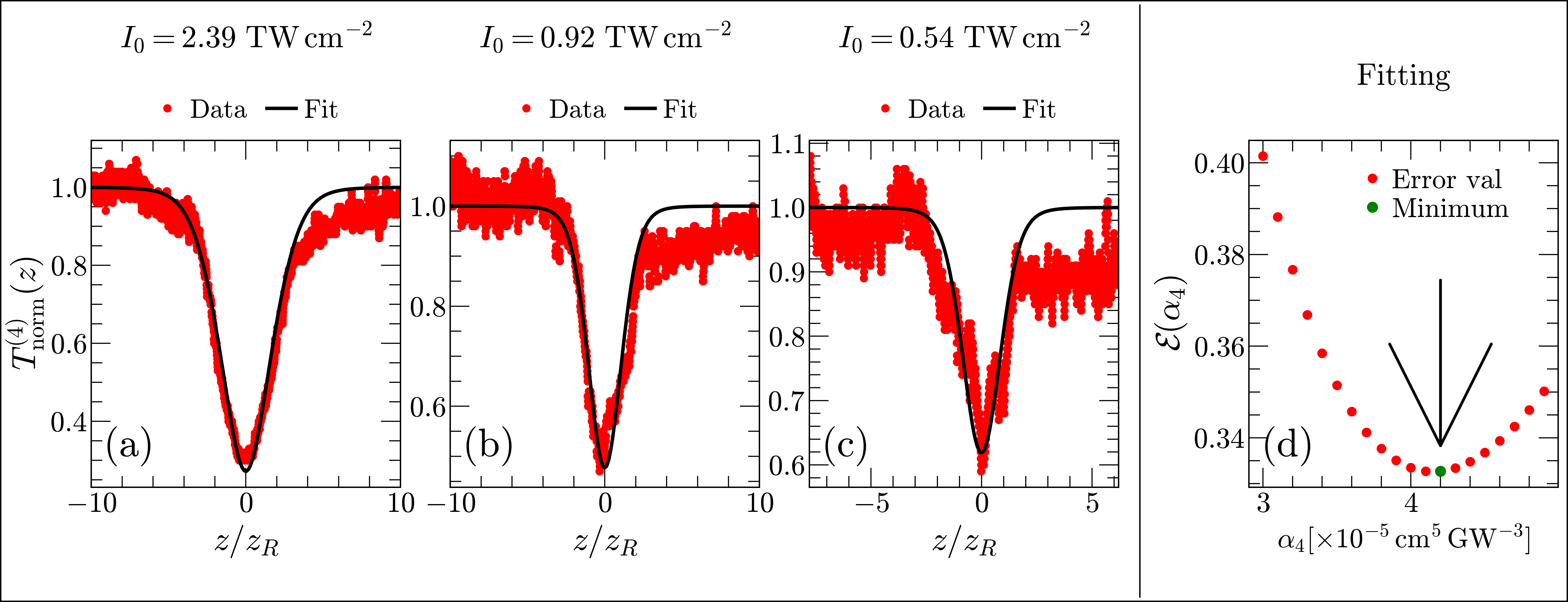}
\caption{{{$z-$scan curves along with the fitting for different peak on axis intensities as (a): 2.39 TW/cm$^2$, (b): 0.92 TW/cm$^2$ and (c): 0.54 TW/cm$^2$. The Fitting has been done with the analytical expression given in \textcolor{blue}{$\S$ \ref{section:FPA}}. (d) shows the fitting method with the analytical expression and find the best value for $\alpha_4$ for $I_0=2.39$ TW/cm$^2$ (shown by green dot).}}}
\label{4 photon absorption}
\end{figure*}

There are earlier measured values for \bgao for (010) and ($\overline{2}10$) plane~\cite{28chen2018characterizations} with the two photon absorption coefficient values respectively 1.2 cm/GW and 0.6 cm/GW. Our measured value along the new direction [100] has a value of similar order.

The TPA value of \bgao turns out to be significantly ($\sim$ 6-30 times) lower than that of GaN. Previous measurements for TPA coefficient value of GaN at GW/cm$^2$ intensity range with picosecond laser found a value of 17-20 cm/GW ~ \cite{GaN_TPA_measurement}. These measurement signifies the role of \bgao as an extreme-low loss material for application in optical resonators and waveguides.

\subsection{Four-photon absorption coefficients}\label{section:FPA}

\subsubsection*{$\blacksquare$ Analytical Expression}

The theoretical formula for $4^\text{th}$ order multiphoton absorption which relates the transmission of a Gaussian beam at a depth $z$ inside a material is given by \textcolor{black}{Correa \textit{\etal}}~ \cite{theoretical_analysis_for_three_four-and_five-photon_absorption} as:

\begin{empheq}{align*}
T_{\text{Norm}}^{(4)}(z) &= \frac{1}{3\sqrt{\pi} \sqrt[3]{3\alpha_4L} \frac{I_0 w_0^2}{w^2(z)}} \\
&\quad \times \int_0^1 \frac{1}{x\sqrt{|\ln(x)|}} \, \mathscr{R}(x,z) \, dx
\label{4pa_analytical_expression_eq}
\end{empheq}

\noindent where,

\begin{align*}
\mathscr{R}(x,z) &= \ln\left( \frac{ \sqrt{ \Delta^2(x,z) + \Delta(x,z) + 1 } }{ \Delta(x,z) - 1 } \right) \\
&\quad - \sqrt{3} \tan^{-1}\left( \frac{2\Delta(x,z) + 1}{\sqrt{3}} \right) + \frac{\sqrt{3}\pi}{2}
\end{align*}

\noindent with,

\[\Delta(x,z)=\sqrt[3]{1+\frac{1}{3\alpha_4Lx^3\left(\frac{I_0w_0^2}{w^2(z)}\right)^3}};\]

\noindent and,

\[w(z)=w_0\sqrt{1+\left(\frac{\lambda z}{\pi w_0^2}\right)^2}\ ; (w_0 \text{ = beam waist})\]

\subsubsection*{$\blacksquare$ Plots of $T^{(4)}_\text{norm}(z)$}
With the best fit for the aforementioned four photon absorption transmission formula (using least square error minimization), the values of $\alpha_4$ for different peak intensities has been given in table \ref{table2} and z scan plots of experimental data along with the fitting has been shown in Fig. \ref{4 photon absorption}(a)-(c). A typical error minimization from fitting has been shown in Fig. \ref{4 photon absorption}(d).

\begin{table}
\centering
\caption{{{Table for fit values of $\alpha_4$ for different peak intensities ($I_0$). Errors written in same format as in table \ref{table1}}}}
\label{table2}
\begin{ruledtabular}
\begin{tabular}{lcr} 
 \rule{0pt}{4mm}$\color{black}E_0\ (\mu\text{J})$ & $\color{black}I_0\ (\text{TW/cm}^2)$ & $\color{black}\alpha_4\ (\text{cm}^5\text{/GW}^3)$ \\ 
 \hline
 \rule{0pt}{4mm}$12\pm0.74$ & $0.54\pm0.04$ & $3.5^{+0.7}_{-0.6}\times10^{-5}$ \\ 
 \rule{0pt}{4mm}$20.3\pm0.912$ & $0.92\pm0.04$ & $4.1^{+0.6}_{-0.5}\times10^{-5}$ \\
 \rule{0pt}{4mm}$52.8\pm2.52$ & $2.39\pm0.12$ & $4.2^{+0.6}_{-0.6}\times10^{-5}$ \\
\end{tabular}
\end{ruledtabular}
\end{table}

To our knowledge, no previous literature has reported the $4^\text{th}$ order absorption coefficient of \bgao. However, similar measurements for GaP and ZnTe report values of FPA coefficients ~ \cite{4PA_GaP_ZnTe}  in the range of   $2.6\times10^{-4}-65\times10^{-4}$ cm$^5$/GW$^3$ and $3.5\times10^{-4}-9.1\times10^{-4}$ cm$^5$/GW$^3$ respectively for intensities in $0.05-0.5$ T\wcm. Similar to the TPA coefficient (for GaN vs \bgao), here the FPA coefficient values of \bgao are $\sim$1-2 orders of magnitude smaller than GaP or ZnTe. This again shows the ultra-low loss nature of \bgao.

\section{Conclusions}

The nonlinear absorption response of unintentionally doped 
single-crystal \bgao was investigated using femtosecond 
open-aperture $z$-scan measurements at 405 and 810 nm. 
Analysis of the intensity dependence of the fractional 
absorption yielded effective power-law exponents close 
to unity and three, respectively, consistent with dominant 
two- and four-photon absorption.

The corresponding nonlinear absorption coefficients were 
extracted using the full analytical transmission expressions 
for Gaussian laser pulses. The effective two-photon absorption 
coefficient exhibited an overall decreasing trend with 
increasing peak intensity, whereas the four-photon absorption 
coefficients remained mutually consistent within the reported 
uncertainties, with values of the order of 
$4\times10^{-5}$ cm$^5$/GW$^3$.

The relatively small multiphoton absorption coefficients 
compared with previously reported values for several 
semiconductor materials highlight the potential of \bgao 
for photonic applications involving intense optical fields. 
These measurements contribute to the characterization of 
higher-order nonlinear absorption in wide-bandgap gallium oxide.
\begin{acknowledgments}
The authors acknowledge major support for this research from the grants RTI4002/RTI4003, Department of Atomic Energy,  Tata Institute of Fundamental Research and partially from the grant JBR/2021/00039  of the Anusandhan  National Research Foundation (ANRF), both of the Government of India.

\end{acknowledgments}

\section*{Author contributions}

The experiment was performed by S.D., S.R., T.A. The Crystal preparation and characterization was done by M.N. The data analysis and draft preparation was done by S.D. Draft modification has been done by V.J. A.P. participated in the discussion and gave valuable comments. The whole project was conceived and supervised by A.B. and G.R.K.

\section*{Disclosures}

The authors declare no conflicts of interest.

\section*{Data Availability}
Data underlying the results presented in this paper are not publicly available at this time but may
be obtained from the authors upon reasonable request

\bibliography{bibliography2}

\section*{Changes From the previous $\boldsymbol{\mathrm{ArXiv}}$ version}

\subsection*{Revised evaluation of the two-photon absorption coefficients}

In the previous version of this manuscript, the two-photon absorption 
(TPA) coefficients were evaluated using the first-order approximation 
of the analytical expression for the normalized transmission in an 
open-aperture $z$-scan measurement.

The full analytical expression for the normalized transmission is 
given by

\begin{equation}
T_{\mathrm{norm}}^{(2)}(z)=
\frac{1}{\sqrt{\pi}\,q(z)}
\int_{-\infty}^{\infty}
\ln\left[1+q(z)e^{-t^2}\right]dt,
\end{equation}

where

\begin{equation}
q(z)=\frac{\alpha_2 I_0 L_{\mathrm{eff}}}
{1+(z/z_R)^2}.
\end{equation}

For negligible linear absorption, $L_{\mathrm{eff}}\approx L$,
where $L$ is the thickness of the crystal.

For $|q(z)|<1$, the logarithmic term can be expanded as

\begin{equation}
\begin{split}
\ln\left[1+q(z)e^{-t^2}\right]
={}&q(z)e^{-t^2}\\
&-\frac{q^2(z)}{2}e^{-2t^2}
+\frac{q^3(z)}{3}e^{-3t^2}-\cdots
\end{split}
\end{equation}

Substituting this expansion into the transmission integral and 
using the standard Gaussian integral,

\begin{equation}
\int_{-\infty}^{\infty}e^{-mt^2}dt
=\sqrt{\frac{\pi}{m}},
\end{equation}

we obtain

\begin{equation}
T_{\mathrm{norm}}^{(2)}(z)=
1-\frac{q(z)}{2\sqrt2}
+\frac{q^2(z)}{3\sqrt3}
-\frac{q^3(z)}{4\sqrt4}+\cdots
\end{equation}

For $q(z)\ll 1$, retaining only the first-order term yields

\begin{equation}
T_{\mathrm{norm}}^{(2)}(z)\approx
1-\frac{\alpha_2 I_0 L_{\mathrm{eff}}}
{2\sqrt{2}\left[1+(z/z_R)^2\right]}.
\end{equation}

This reduced expression has also been employed in earlier 
investigations of the nonlinear optical properties of 
$\beta-$Ga$_2$O$_3$ by Chen \textit{et al.}~\cite{28chen2018characterizations}.

Considering the small thickness of our crystal 
($L=80~\mu$m) and the relatively small values of the TPA 
coefficients reported for $\beta-$Ga$_2$O$_3$ in the literature, 
the first-order approximation was initially adopted for 
fitting the experimental transmission data.

However, upon further examination, we found that despite the 
small crystal thickness and relatively weak TPA coefficient, 
the high peak laser intensities employed in our experiments 
result in appreciable values of the dimensionless nonlinear 
absorption parameter,

\begin{equation}
q_{\mathrm{max}}=q(0)=\alpha_2 I_0 L_{\mathrm{eff}}.
\end{equation}

For the experimental conditions investigated in this work, 
the estimated values of $q_{\mathrm{max}}$ are of the order 
of unity. Consequently, the condition $q(z)\ll 1$ is not 
sufficiently satisfied in the vicinity of the focal position, 
and the contributions from higher-order terms in the 
mathematical expansion cannot be neglected.

In contrast to the weaker nonlinear absorption regime 
investigated by Chen \textit{et al.}, the present measurements 
extend towards the TW/cm$^2$ intensity regime, necessitating 
the evaluation of the full transmission integral.

In the present version, therefore, the TPA coefficients have 
been recalculated by numerically evaluating the full integral 
expression without employing the first-order approximation. 
The corresponding fitting curves, TPA coefficients, 
uncertainties, figures, tables, and relevant discussions 
have been updated accordingly.

The underlying experimental transmission data remain 
unchanged. The revision modifies the quantitative values 
of the extracted TPA coefficients while retaining the 
principal conclusions of the investigation.

\subsection*{Addition of ORCID identifiers}

The ORCID identifiers of the authors have been included 
in the present version wherever available.

\end{document}